\documentclass[superscriptaddress,amsmath,amssymb,aps,prl,twocolumn]{revtex4-2}

\usepackage[margin=1in]{geometry}
\usepackage{graphicx} 

\usepackage{subfig}
\usepackage{url}

\begin{document}

\title{Optical Ground Station at the University of North Dakota: Availability and Atmospheric Site Conditions}

\author{Corbin Giroux\textsuperscript{*}}
\affiliation{Department of Physics and Astrophysics, University of North Dakota, Grand Forks, North Dakota, USA}
\email{corbin.giroux@und.edu} 
\author{Yamuna Thapa}
\affiliation{Department of Physics and Astrophysics, University of North Dakota, Grand Forks, North Dakota, USA}
\author{Ashley Vos}
\affiliation{Department of Physics and Astrophysics, University of North Dakota, Grand Forks, North Dakota, USA}
\author{Christopher Scott}
\affiliation{Department of Physics and Astrophysics, University of North Dakota, Grand Forks, North Dakota, USA}
\author{Elaganuru Bashaiah}
\affiliation{Department of Physics and Astrophysics, University of North Dakota, Grand Forks, North Dakota, USA}
\author{Markus Allgaier}
\affiliation{Department of Physics and Astrophysics, University of North Dakota, Grand Forks, North Dakota, USA}

\begin{abstract} 
Free space optical communication between ground and space assets promises higher data rates than RF links. Ground stations can be built at lower cost, and optical payloads have small size, weight and power consumption. Optical links rely on a clear line of sight and adaptive optics. Therefore, cloud cover fraction, viewline, and atmospheric turbulence need to be carefully characterized in order to quantify station availability, design optical systems, and network optimization. Here, we describe the site, atmospheric turbulence, cloud cover, and station availability for a new optical ground station at the University of North Dakota. Atmospheric measurements were acquired over a period of one year. The cloud cover fraction derived from zenith temperature is found to average 45.6\%, largely decorrelated from other optical ground station sites around the globe. The atmospheric distortion is characterized by the seeing and Fried parameter and is found to be an average of 1.7 arcsec and 7.98 cm, respectively, which were considered in the design of our adaptive optics system. Including the effects of viewline and cloud cover, we predict a maximum average daily signal of 27.5 minutes an orbital inclination of $60^\circ$ for a 500 km altitude low earth orbit. Once complete in early 2027, the optical ground station will be used as a user facility supporting workforce development and research projects in collaboration with industry and government partners. The facility will be able to support quantum links in parallel with classical SDA standard optical links.
\end{abstract}

\maketitle

\section{Introduction}\label{sec1}

Satellites play an important role in modern day communication efforts by transmitting information over vast distances. Satellite constellations, telecommunication networks, and scientific satellites utilize some form of ground to space communication. Radio frequency (RF) transmission is used to transmit data between satellites and ground stations. However, there is growing capacity need due to the increase in the number of deployed satellites. The increase in the number of deployed satellites leads to a cascading effect on data capacity. Since there are more satellites deployed, more information is needed to be transmitted, which requires more cost-effective ground stations, higher data rate links, or both~\cite{ghassemlooy_emerging_2015, kodheli_satellite_2021, fehske_global_2011}. High-rate satellite links use RF frequencies in the K-Band (18-27 GHz) or Ka-Band (27-40 GHz). The single channel data rates provided by these range from 100-300 Mbps \cite{blanco_waveform_2006, lewis_integrated_2015}. 

RF communication can achieve high data rates, but it is restricted by available RF spectrum~\cite{kaushal_optical_2017}. Increasing data rates generally requires larger bandwidths, leading to costly spectrum licensing~\cite{kaushal_optical_2017}. Free space optical communication (FSOC) has promising qualities that can overcome some of the challenges with RF communication. FSOC utilizes light beams in the near infrared frequency to transmit data in a direct line of sight from satellite to optical ground station (OGS) or satellite to satellite. There are many redeeming qualities of FSOC that make it a desirable complement to RF transmission, such as its unlicensed spectrum, high bandwidth, greater security, and lower cost of implementation \cite{kaushal_optical_2017, anbarasi_review_2017,krynitz_lunar_2023, khalighi_survey_2014}.

FSOC is currently in use for both space-to-ground and satellite-to-satellite links. Inter-satellite links (ISLs) are formed between satellites in a satellite constellation. ISLs gain all of the advantages of FSOC and can provide global internet, low latency, and are highly cost effective. These advantages are leading some organizations to develop and implement ISLs. Several satellite networks using this technology include the European Data Relay Satellite System, SpaceX, and Telesat \cite{european_space_agency_edrs_2015,chaudhry_laser_2023,jansson_telesat_2022}. In space-to-ground satellite FSOC links, satellites must form links through the atmosphere to a terrestrial OGS. Communicating through the atmosphere poses several challenges that lead to signal degradation or complete loss. The main contributors are atmospheric turbulence, aerosol particles, and cloud cover \cite{khalighi_survey_2014}. However, the promise of higher data rates with FSOC, on the order of 100 Gbps, is a strong argument to implement strategies that overcome this loss of data \cite{majumdar_free-space_2005}. OGSs such as those in the German and Australian OGS Network or NASA network have found success in using adaptive optics (AO) systems to counteract altered signals \cite{rattenbury_update_2025,israel_nasas_2024}.

To make any link with ground to space FSOC, direct line of sight is required. This affects the time window for an OGS to link with a satellite. The limiting factors are the inclination of the satellite, view line, cloud cover, and other factors due to the telescope infrastructure. Showing weather correlations between different sites are relevant for network optimization and minimizing total network dropouts as well. To know if a location is a suitable candidate for an OGS, these characteristics can be simulated or observed beforehand.

Here, we present a site description of the OGS at the University of North Dakota’s (UND) Department of Physics and Astrophysics. We show physical features of our OGS and its location, an atmospheric description of our location, and a report on predicted station availability. The OGS supports the Space Development Agency (SDA) 3.2.0 standard and is capable of effective ground-to-space links with any satellite that follows the same standard \cite{space_development_agency_optical_2025}. The OGS houses a main 70 cm aperture, AO, and separate 10 cm uplink aperture, as well as a turnkey SDA standard modem. Atmospheric measurements were acquired over a one-year period. The Cloud cover was found to be 45.6\%. The atmospheric distortion was characterized by the seeing and Fried parameter and was found to be an average of 1.7 arcsec and 7.98 cm. Lastly, the predicted average daily signal from satellites with a realistic view line yields a peak average of 60 minutes at an orbital inclination of 60º and satellite elevation of 500 km. Quantum links can be run in parallel with the classical channel. Specifically, a classical channel can drive the AO system and the pointing, acquisition, and tracking (PAT) sequence, while a quantum channel can be received in parallel. The main use of our OGS will be for workforce development in roles such as satellite operations and research. In the following sections, we present a site description, atmospheric conditions, and station availability breakdown of the OGS.

\section{Site Description}\label{sec2}
UND is located in Grand Forks within the Red River Valley of North Dakota. The OGS supports satellite-to-ground FSOC based on the SDA OCT 3.2.0 standard and is intended to facilitate workforce development, collaboration with government and industry partners, and research related to FSOC.  The OGS is located at Witmer Hall ($47.920424^\circ$ N, $97.068863^\circ$ W) at an elevation of 254 m above mean sea level. On the rooftop of the facility, a 700 mm-aperture PlaneWave Instruments RC700 telescope serves as the optical downlink receiver, paired with a 100 mm-aperture refracting telescope for the optical uplink. To support both optical paths, the station integrates a HartSCI Clearstar LC AO system with automated pointing, acquisition, and tracking (PAT). This system mitigates atmospheric turbulence by providing wavefront correction for the downlink and pre-compensation for the uplink. Inside the facility, a temperature-controlled laser lab space is equipped with an SDA-compatible optical communication modem, transmitter, receiver hardware, optical tables, additional laser sources, detectors, optical and RF test equipment. Optical fibers connect signals from the lab to the rooftop installation, so user payloads can be integrated at either location. The campus also features a 3.5 km round-trip free-space optical test line for hardware validation. Further details of the UND OGS are summarized in Table~\ref{tab:ogs_specs}.

\begin{figure*}[t]
    \centering
    \includegraphics[width=0.75\textwidth]
    {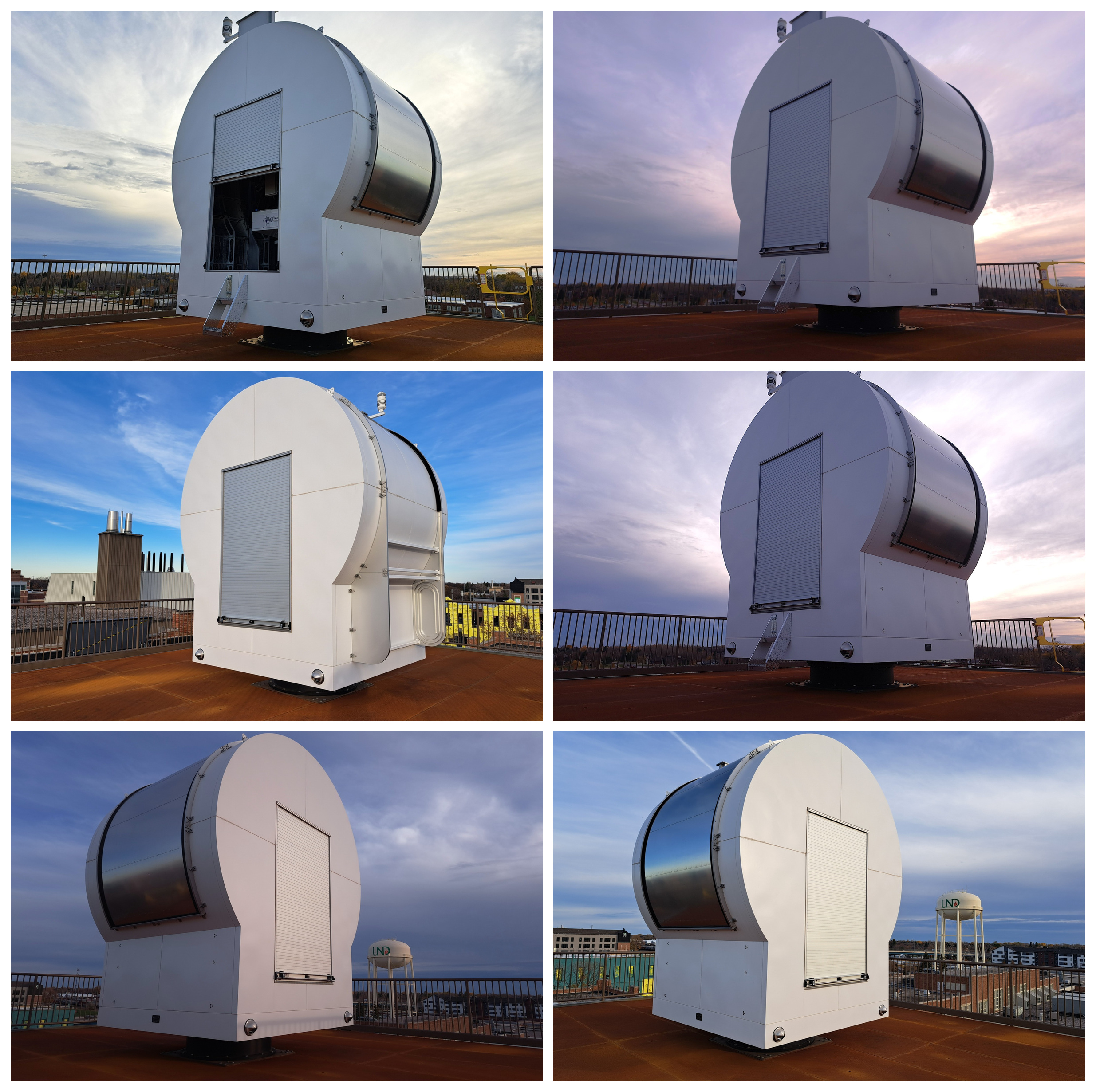}
    \caption{Exterior views of the UND optical ground 
    station installed on the rooftop of Witmer Hall.}
    \label{fig:ogs_exterior}
\end{figure*}

\begin{table}[htbp]
\centering
\caption{Technical specifications and communication capabilities of the UND OGS.}
\label{tab:ogs_specs}
\small
\begin{tabular}{@{}p{0.47\columnwidth}p{0.43\columnwidth}@{}}
\hline
\textbf{Parameter} & \textbf{Specification} \\
\hline
Location & Grand Forks, North Dakota \\\\

Receiving telescope aperture (mm) & 700 \\\\

Transmitting telescope aperture (mm) & 100 \\\\

Minimum satellite elevation (deg) & Azimuth-dependent \\\\

Maximum telescope slew speed (deg/s) & 50 \\\\

Receiving wavelength (Rx) (nm) & 1553.33 or 1536.63 \\\\

Transmitting wavelength (Tx) (nm) & 1536.63 or 1553.33  \\\\

Communication standard compatibility & SDA OCT 3.2.0 \\\\

Optical wavelengths (nm) and channel numbers & 1553.33 (C30), 1536.61 (C51)\\\\

Maximum data rate (Gbps) & 2.5 \\\\

Adaptive optics and pointing system &
HartSCI Clearstar LC with automated PAT \\\\

SDA optical modem & WORK Microwave DOG-M1 \\\\

Atmospheric monitoring system & Miratlas Skymonitor \\\\
\hline
\end{tabular}
\end{table}

\begin{figure}[!htbp]
    \centering
    \includegraphics[width=\columnwidth]{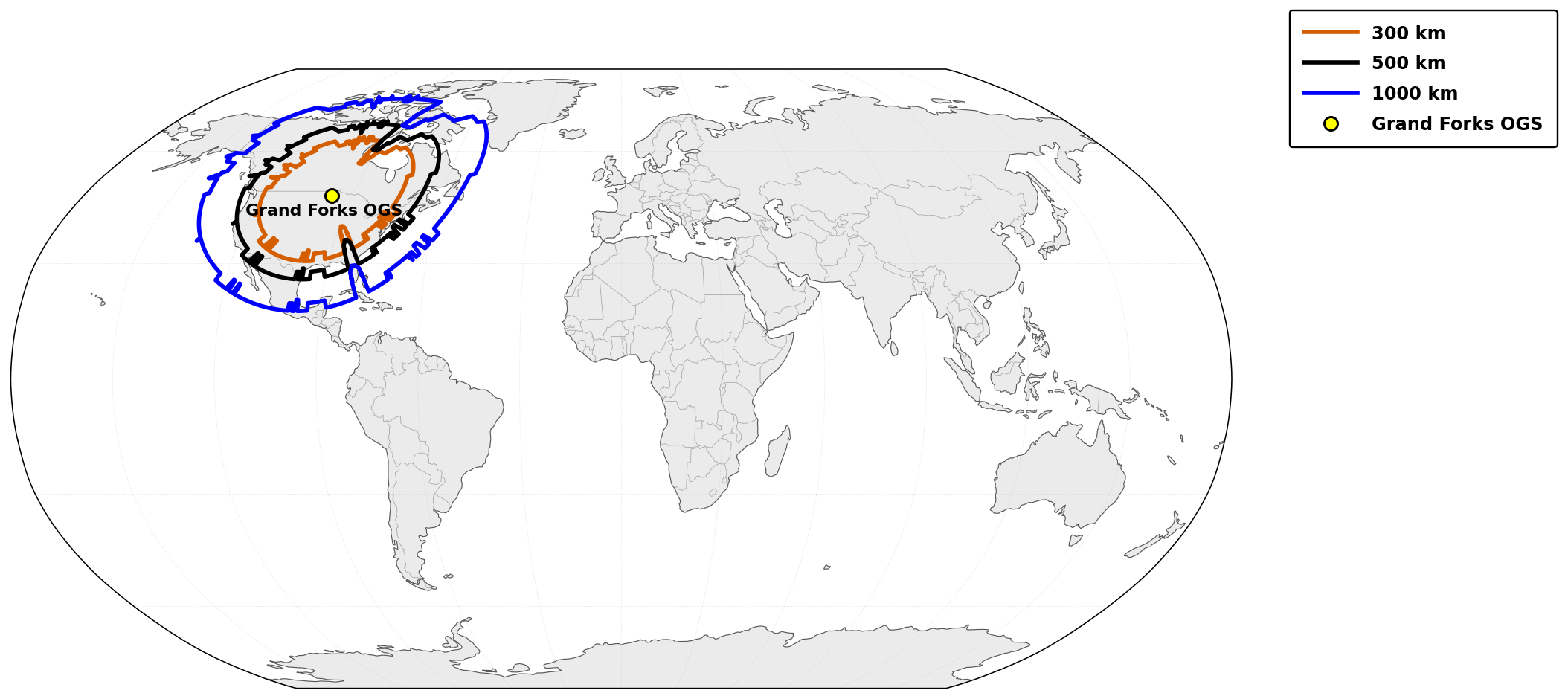}
    \caption{Geographical viewing boundaries of the UND optical
ground station at different satellite altitudes.}
    \label{fig:ogs_visibility}
\end{figure}

The OGS's geographical location and azimuth-dependent viewing boundaries influence satellite visibility at different orbital altitudes. A view from the roof of Witmer Hall is shown in Figure~\ref{fig:ogs_exterior}. Using the measured azimuth-dependent elevation limits of the OGS, the corresponding geographical viewing boundaries were calculated and projected onto a map for satellite altitudes of 300, 500, and 1000 km, as shown in Figure~\ref{fig:ogs_visibility}. The orange, black, and blue lines represent the geographical visibility boundaries at 300, 500, and 1000 km, respectively. As satellite altitude increases, the geographical viewing region expands, allowing satellites to be observed at greater ground distances from the OGS.

\section{Atmospheric Conditions}\label{sec3}
North Dakota's continental climate is characterized by cold winters, warm summers, and strong winds~\cite{NOAA_LCD_KGFK_2023}. Frequent cloud cover and snowfall occur during winter, while thunderstorms are common during summer. These weather conditions can reduce the availability of satellite-to-ground FSOC links~\cite{kaushal_optical_2017}. We monitor all atmospheric properties recommended by the Consultative Committee for Space Data Systems, however the two major factors affecting a site’s atmospheric conditions that we will focus on are cloud cover and atmospheric turbulence \cite{consultive_committee_for_space_design_systems_atmospheric_2022}. To monitor all needed weather and atmospheric data, a \textit{Miratlas Skymonitor} instrument package was installed in the vicinity of the OGS and monitored from March 2025 to the current day. Data collected between March 2025 and March 2026 was used to analyze cloud cover fraction, atmospheric seeing, and Fried parameter. Cloud cover was derived from the zenith temperature, which was found using \textit{Miratlas} weather instruments. Then a comparison was made to public cloud cover data in order to calibrate the derived cloud cover. 

\begin{figure}[!h]
\centering
        \includegraphics[width=\columnwidth]{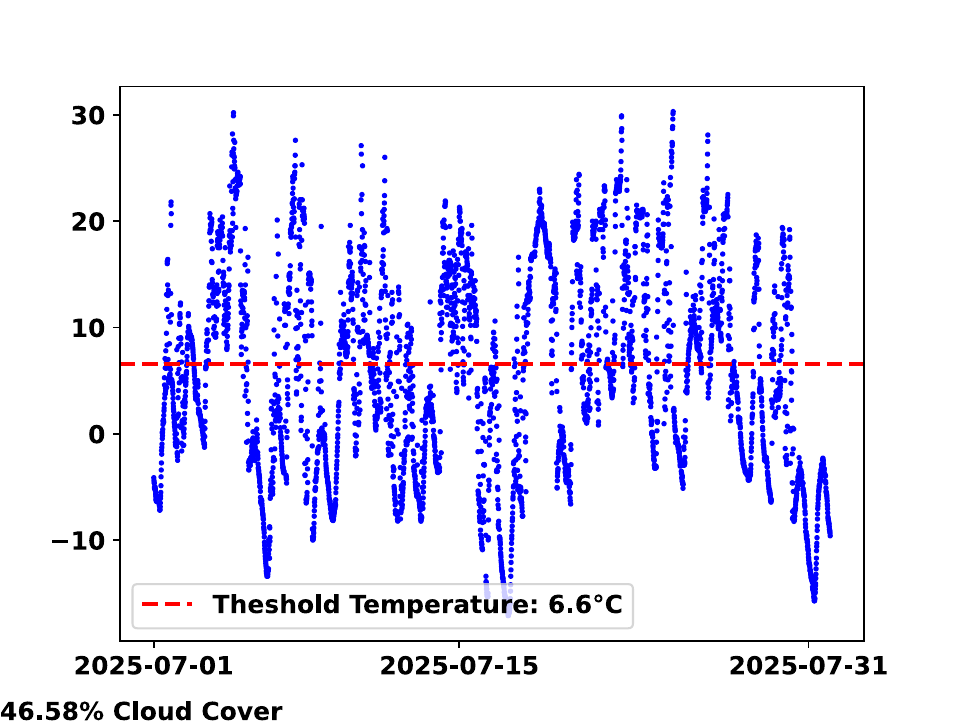}
        \caption{Scatter plot of the zenith temperature ($^o$C) vs. the date and time, with the average zenith temperature as a red dashed line and the cloud cover of the month provided in the bottom left corner. The time period is 4/1/2025 to 3/31/2025.}
        \label{fig:C1}
\end{figure}

\begin{figure}[ht]
        \includegraphics[width=\columnwidth]{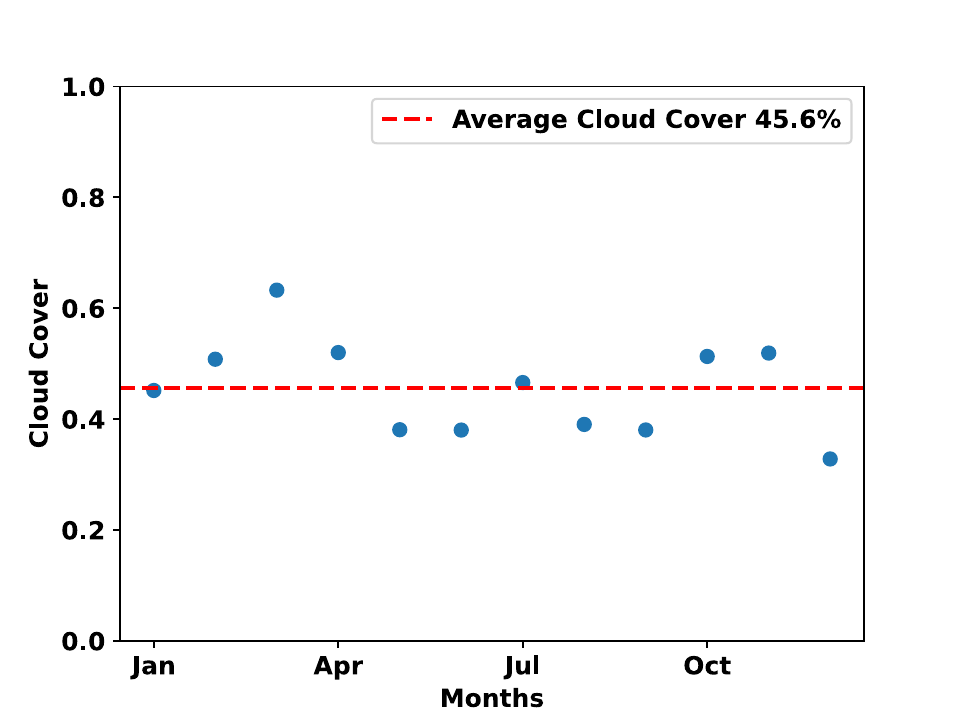}
        \caption{Scatter plot of derived cloud cover as a percentage vs. month, with the average of all months as a dashed red line. The time period spans January 2024 to December 2025.}
        \label{fig:C2}
\end{figure}

Cloud cover is represented as  the percentage of time the sky in a certain area has cloud cover, which completely annihilates optical signal due to water absorption and scattering. Predicting and monitoring cloud cover is therefore vitally important when estimating link duration of an OGS. Our OGS site uses the zenith temperature to determine a cloud cover fraction, which the zenith temperature is measured using two long wave infrared radiometric thermopiles \cite{jabet_c-dimm_2021}. We then calculate a threshold temperature found from the midpoint of the maximum and minimum temperature over the period of measured zenith temperature. Finally, we compare each temperature point to the threshold and consider any point above the threshold to be cloudy \cite{smith_measuring_2008}. We used this method to process 12 month-long sections, July 2025 is provided as an example in Figure \ref{fig:C1}. Then, each monthly average was plotted in Figure \ref{fig:C2} to give an overall average for a year-long period. This period was from 4/1/2025 to 3/31/2025. The year-long average was 45.6\%, the lowest cloud cover was 32.80\% during the month of December, and the highest cloud cover was 63.25\% during the month of March.

\begin{figure}[ht]
        \centering
        \includegraphics[width=\columnwidth]{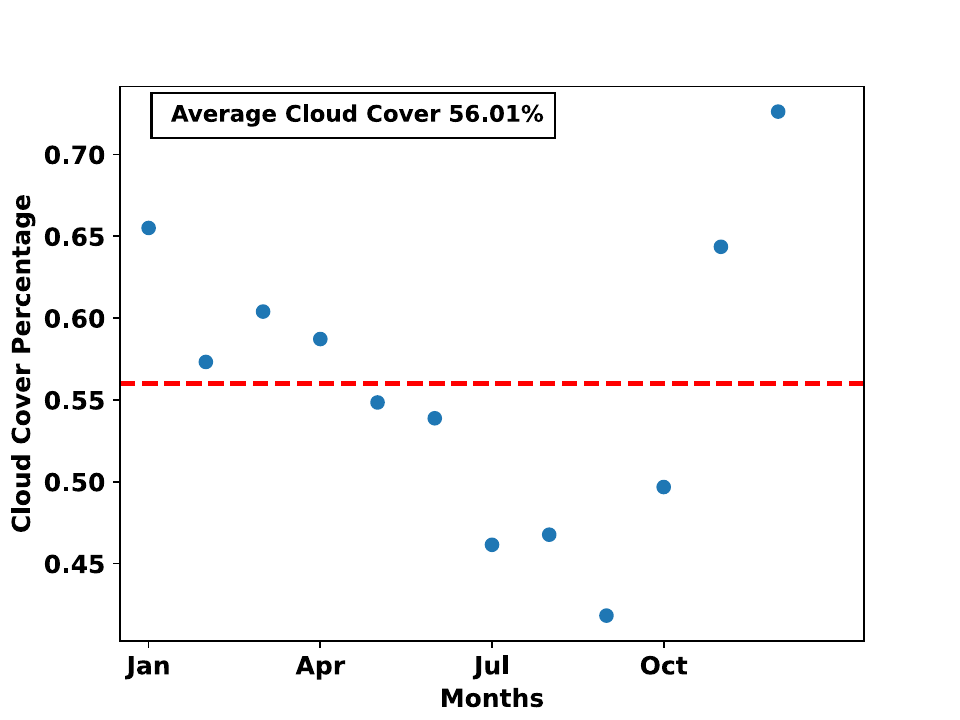}
        \caption{Scatter plot of cloud fraction percentage vs. month, with the average of all months as a dashed red line.}
        \label{fig:C3}
\end{figure}
    
Although the reported numbers derived from the zenith temperature represent in-situ measurements of cloud cover frequency, we consult Visual Crossing's Weather Query Builder for a historical backlog of weather data, including the cloud cover percentage to compare with \cite{visual_crossing_visual_nodate}. There must be a distinction made between the derived cloud cover and the cloud cover percentage. Derived cloud cover only considers one section of the sky per rate of measurement, so it is the percentage of time the sky is considered cloudy, whereas the cloud cover percentage provided by Visual Crossing is the percentage of sky that is cloudy. These two types of cloud cover measurements, whether ground based and satellite based, are strongly related, but not identical \cite{smith_measuring_2008, amt-19-3137-2026}. In Figure \ref{fig:C3} we show the cloud cover percentage that spans the years 2024 to 2025 using data collected from the KGFK, KRDR, KCKN, KTVF and GLRM5 weather stations, all within 85 km of Grand Forks, ND.

\begin{figure*}[ht]
        \centering
        \includegraphics[width=0.9\textwidth]{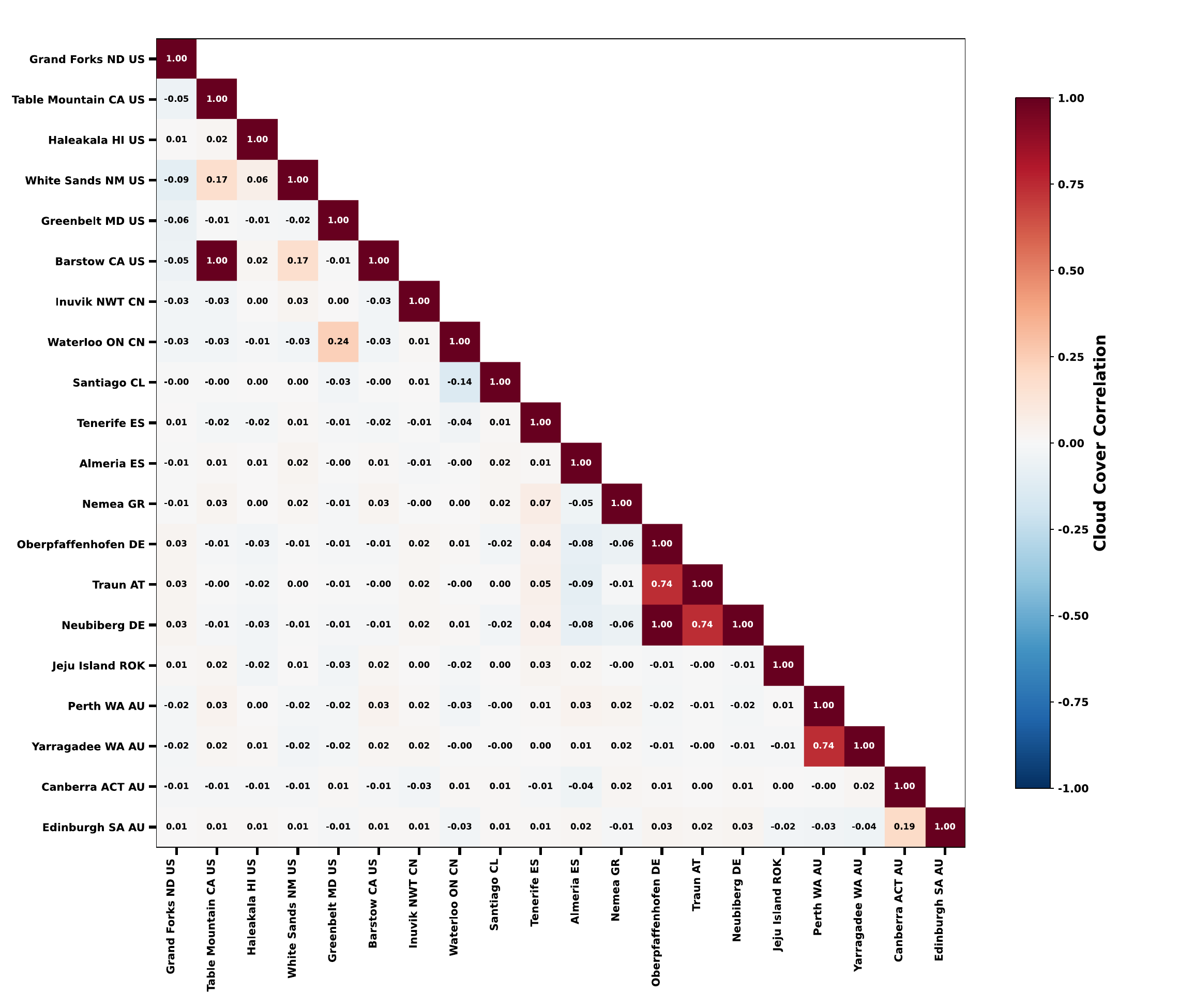}
        \caption{A correlation graph of our OGS and other OGS locations. The color bar denotes the intensity of correlation, were -1 is anti-correlated and +1 is directly correlated.}
        \label{fig:C4}
\end{figure*}

A correlation graph was created to understand how Grand Forks, ND’s weather is correlated with other sites that house OGSs. Decorrelated cloud cover is desirable for an OGS network \cite{fuchs2015ground}. To derive correlation coefficients for daily cloud cover between different sites, we use the daily cloud cover product from the NASA POWER dataset \cite{NASA_POWER_Data}. Figure \ref{fig:C4} shows correlation coefficients between cloud cover time series for Grand Forks, ND, with 18 other locations around the world. The first column shows correlation coefficients between our site and all other sites, correlations between other sites are shown in the rest of the matrix. We find no correlation coefficients larger than 0.03 between Grand Forks and other ground stations. In comparison, two ground stations in California are strongly correlated with each other (1.0), so are stations in Germany and Austria (0.74-1.0) and those in Australia (0.73). This result merely states that out site is sufficiently far away from other sites that cloud cover would in theory be largely decorrelated in case a global network of OGS ever manifests.

\begin{figure}[ht]
    \centering
    \includegraphics[width=\columnwidth]{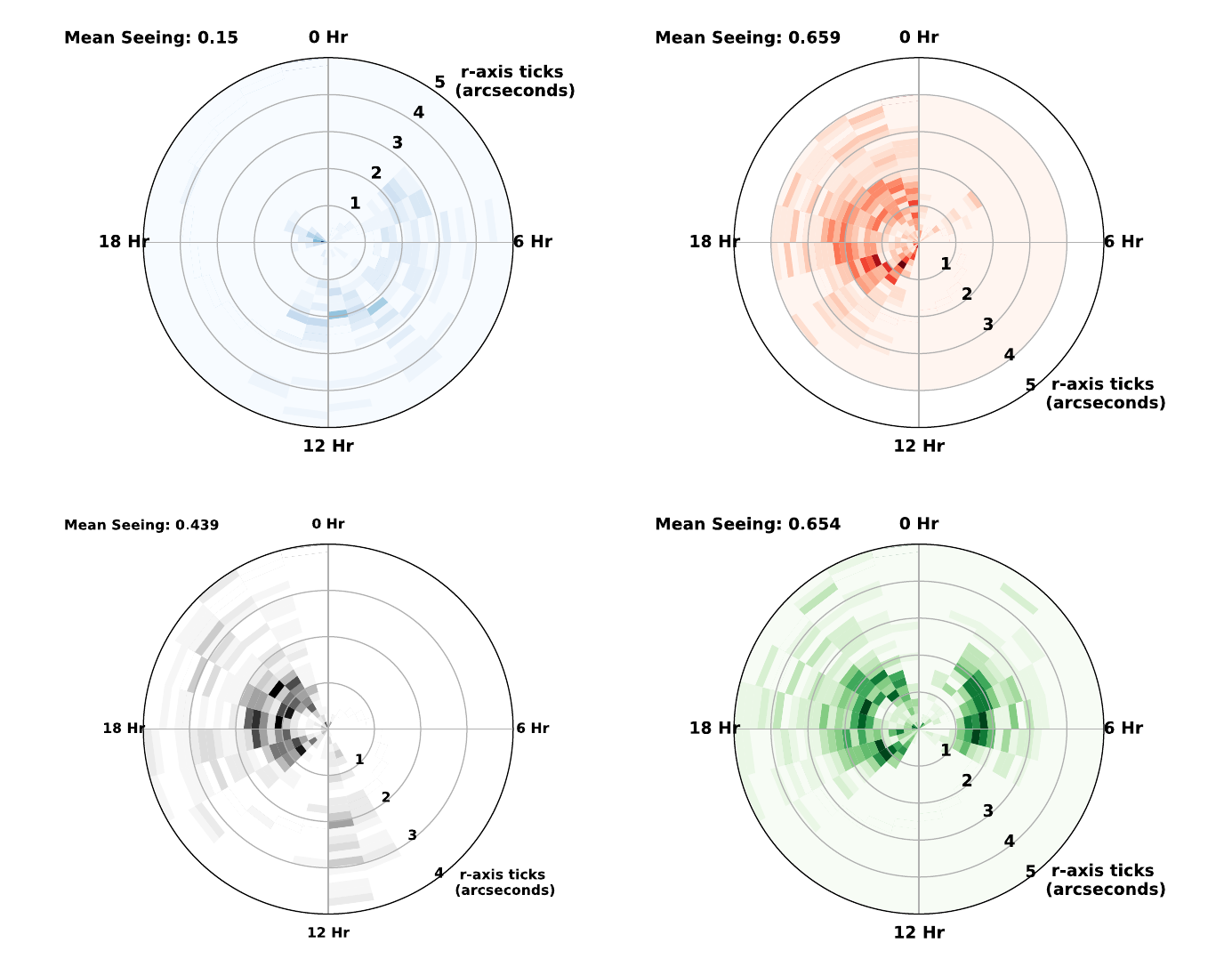}
    \caption{2D polar histograms with seeing value over month long periods with angle values as hours in a day (UTC) and radius as seeing (arcsec).}
    \label{fig:CombinedSeeing}
\end{figure}

\begin{figure}[ht]
    \centering
    \includegraphics[width=\columnwidth]{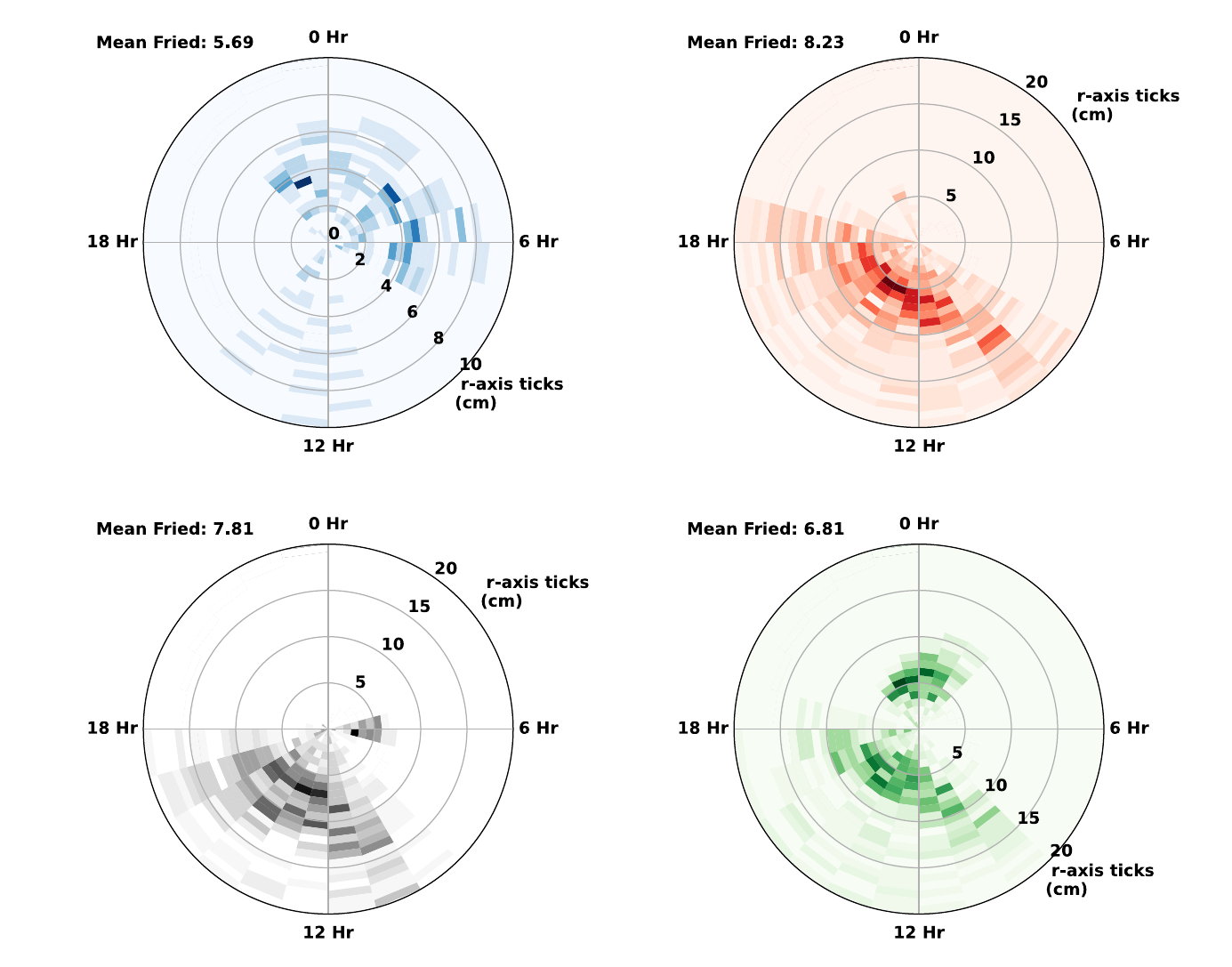}
    \caption{2D polar histograms with Fried parameter value over month long periods with angle values as hours in a day (UTC) and radius as Fried parameter (cm)}
    \label{fig:CombinedFried}
\end{figure}

Cloud cover is not the only variable that can hinder FSOC, atmospheric turbulence can play a large role in signal distortion if not properly addressed. Here, we provide an analysis of two atmospheric variables, the seeing and Fried parameter, at our specific site. Seeing is defined as the angular blurriness of an object as viewed through an atmosphere and the Fried parameter is the diameter of a circular optic in which the incoming wavefront aberration due to atmospheric turbulence is equal to 1 radian. So, for a suitably large aperture, the angular resolution is limited by the atmospheric turbulence and not the aperture size. This necessitates both a large telescope and small, consistent Fried parameter for our OGS. Atmospheric turbulence was measured using a compact differential image motion monitor pointed at Polaris (C-DIMM) and SHAdow BAnd Ranger (SHABAR) which monitors solar scintillation, both Miratlas instruments \cite{lamotte_autonomous_2023,jabet_c-dimm_2021}. Analyzing the seeing and Fried parameter, we show that there are no anomalies and the measured seeing is acceptable. Figure \ref{fig:CombinedSeeing} shows the frequency of seeing values per hour of day for a month-long duration, for different months. Generally, seeing values peak during the early afternoon and midnight. Figure~\ref{fig:CombinedFried} is a similar layout with Fried parameter.

\section{Station Availability}\label{sec4}

Station availability describes the average fraction of time for which a clear line of sight is available between orbiting satellites and the OGS. It is primarily affected by the orbital altitude and inclination of the satellite, but station availability also accounts for interruptions due to weather and the surrounding obstacles blocking the view line, such as tall buildings or trees. In modeling station availability, simulations focus on calculating the average signal duration and number of overpasses as a function of altitude and inclination impeded by the view line and cloud cover.

\begin{figure}[!h]
        \centering
        \includegraphics[width=\columnwidth]{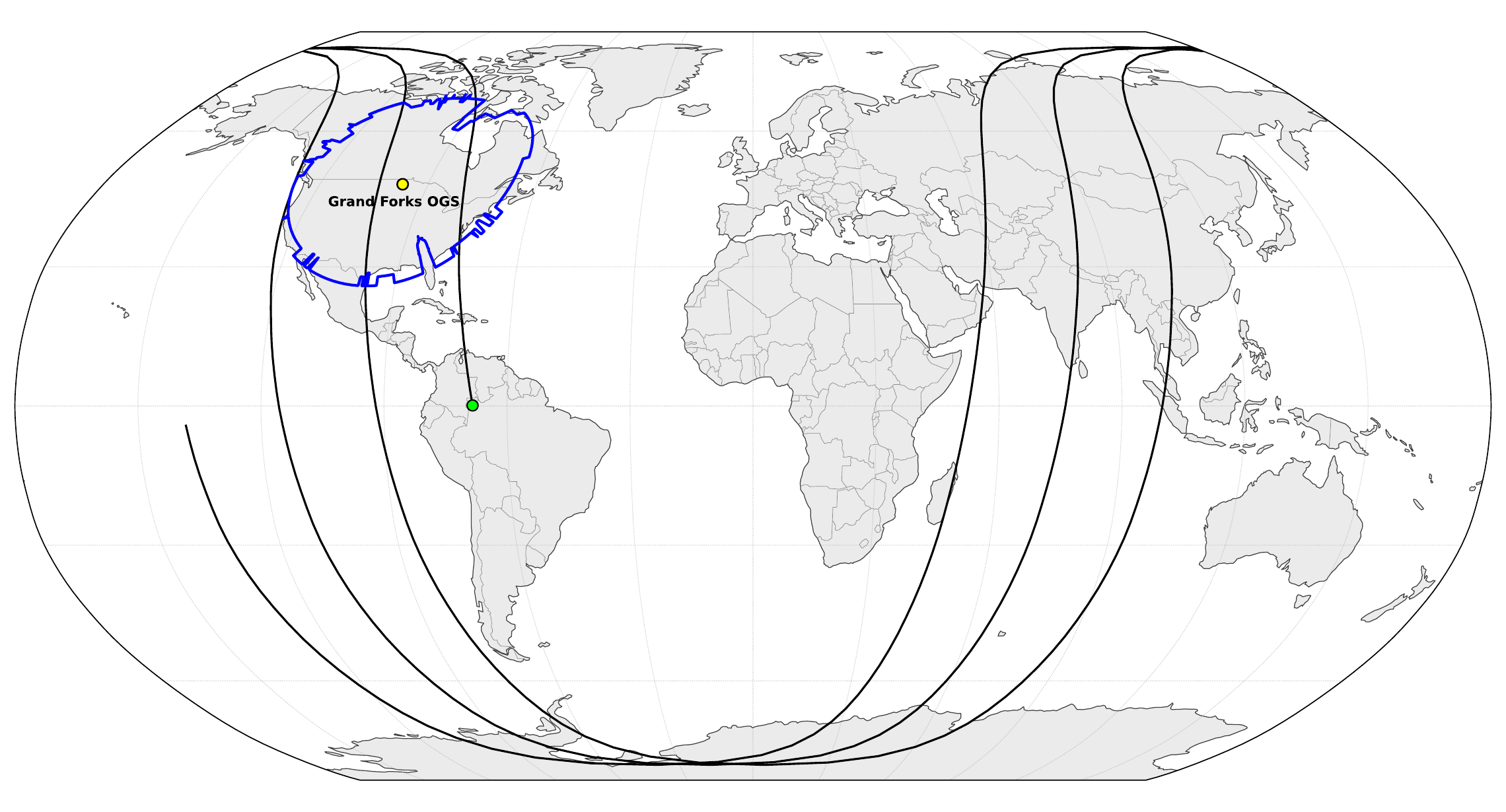}
        \caption{Predicted satellite ground track for UND ROADS 1 with UND OGS and view line marked~\cite{UNDROADS}}
        \label{fig:A2}.
    \end{figure}

Simulations are run to calculate the average station availability for altitudes of 300, 500, and 1000 kilometers, representing different low earth orbit shell altitudes. Artificial two-line elements describing orbits of different mean motion and anomaly are created to simulate orbits at each altitude via a \textit{python} code using the \textit{beyond} package ~\cite{beyond_python}. Figure ~\ref{fig:A2} shows an example ground track with the station view line. The UND OGS view line is determined by taking measurements for the azimuth and elevation of the surroundings which block line-of-sight for the OGS. The list of coordinates is then used to plot the view line. For a clear line of sight at zero degrees of elevation, the link budget available which follows SDA minimum standard can support a range all the way to the maximum view line and beyond into the atmosphere.

\begin{figure}[!h]
\centering
\subfloat[Altitude of 300 km]{\includegraphics[width=.4\textwidth, keepaspectratio]{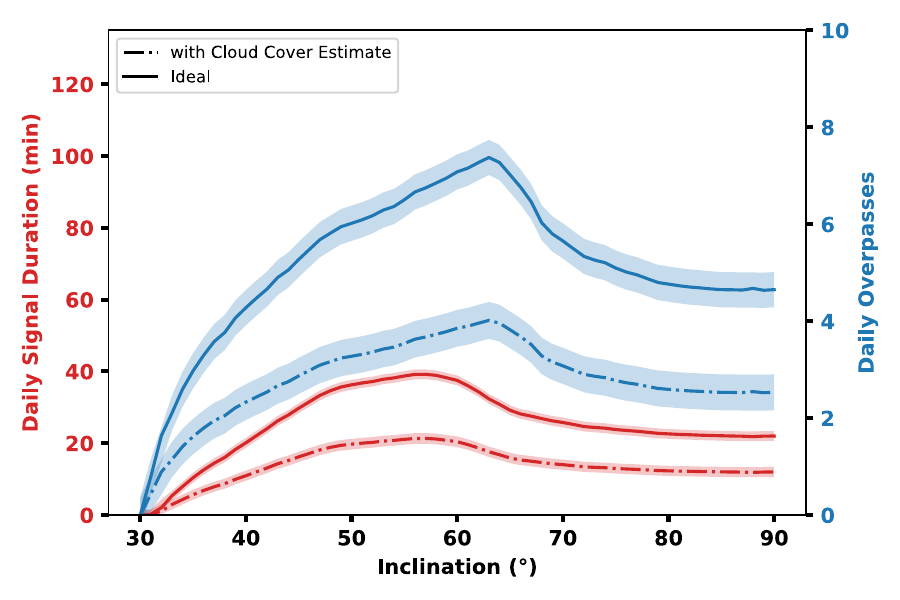}}\label{fig:AS1}
\subfloat[Altitude of 500 km]{\includegraphics[width=0.4\textwidth, keepaspectratio]{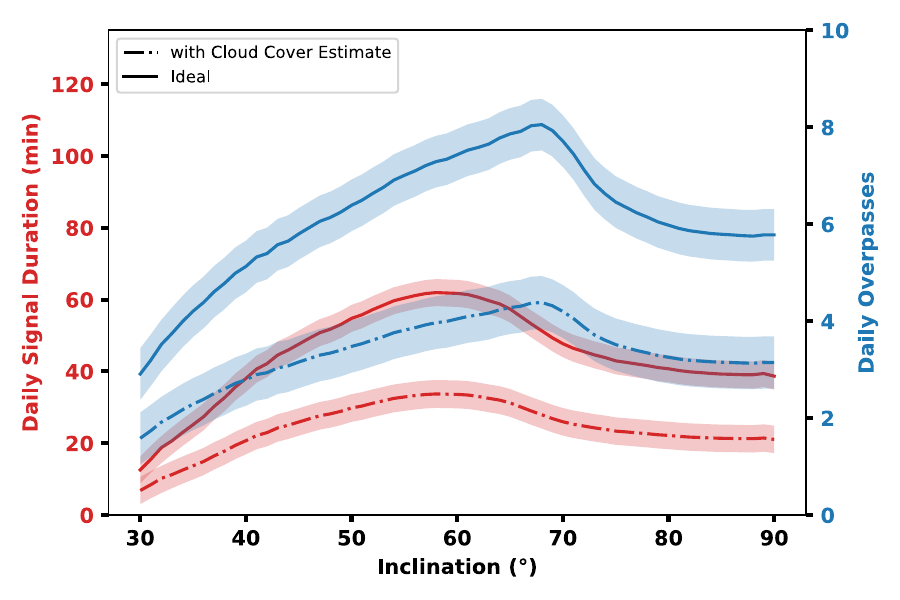}}\label{fig:AS2}
\subfloat[Altitude of 1000 km]{\includegraphics[width=0.4\textwidth, keepaspectratio]{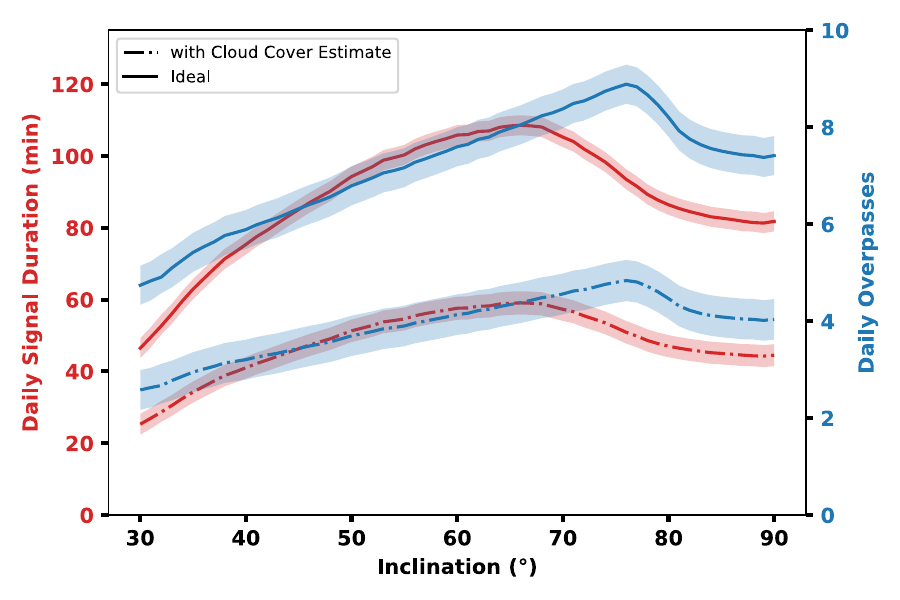}}\label{fig:AS3}
\caption{Station availability comparisons for altitudes of 300 km (a), 500 km (b), and 1000 km (c).}
\label{fig:A1}
\end{figure}

For each altitude, the daily station availability is simulated by varying inclination in steps of one degree. In addition, for each degree of inclination, ten different values of mean anomalies are simulated. These ten trials each calculate the average satellite duration and number of passes per day as propagated over a week in steps of thirty seconds. The average of the satellite duration and number of passes per day of the ten mean anomaly trials per inclination is taken, giving the average signal duration and number of overpasses per day for each degree of inclination. In Figure~\ref{fig:A1} a moving average for each data set over five degrees of inclination is plotted. To account for cloud cover, the data collected from this method is then scaled by the average cloud cover fraction for Grand Forks, 0.456, subtracted from 1, and plotted alongside the unscaled data.

Figure~\ref{fig:A1} display the findings. In each, four data sets are plotted: daily signal duration, daily overpasses, and each component scaled for cloud cover. The bold line for each data set represents a moving average with an interval of five degrees of inclination, and the shaded line for each represents the bounds of the raw data. For an altitude of 300 kilometers, maximum daily signal duration occurs at an inclination of 57 degrees; accounting for cloud cover, the total duration is 21.3 minutes per day. However, maximum possible daily signal duration is 39.2 minutes. Maximum daily overpasses peaks at 63 degrees of inclination and 4.0 operable passes with cloud cover. Maximum possible number of daily overpasses is 7.4. The maximum daily signal duration for an altitude of 500 kilometers occurs at an inclination of 58 degrees and 33.7 minutes with cloud cover, while the maximum possible signal duration is 62.0 minutes. Daily overpasses peak at 68 degrees and 4.4 operable passes per day with cloud cover, with a maximum possible number of passes of 8.1. Finally, for an altitude of 1000 kilometers, maximum daily signal duration occurs at an inclination of 66 degrees and 59.0 minutes with cloud cover, while the maximum possible daily signal duration is 108.5 minutes. Additionally, daily overpasses peak at 76 degrees of inclination and 4.9 operable passes with cloud cover, while maximum possible number of daily overpasses is 8.9.

\newpage
\section{Conclusion}\label{sec6}
While promising lower cost and higher data rates for space communication, FSOC is strongly affected by cloud cover and atmospheric turbulence. We presented an analysis of these conditions at the site of UND's OGS in Grand Forks, North Dakota, USA. Atmospheric turbulence causes wavefront distortion or loss and were found to be an average of 1.7 arcsec and 7.98 cm. Cloud cover average was found using our own weather instruments and is reported as 45.6\%. Lastly, station availability is affected by local terrain and altitude of the satellite. FSOC is becoming a useful tool in satellite communication. Once complete in early 2027, UND's OGS will begin to support workforce development and research, with the goal to ultimately becoming available as an OGS as a service (GaaS).

\subsection*{Author Contributions}

CG carried out instrument setup, cloud cover and turbulence analysis, and led manuscript development. YT implemented the code for calculating station visibility, and aided with manuscript writing. AV measured the viewline, assisted with availability calculations, and assisted with manuscript writing. CS set up the free-space beamline, calculated the cloud cover correlation matrix, and assisted with manuscript writing. EB assisted with manuscript development and project supervision. MA supervised the project and assisted with manuscript development. 

\subsection*{Data Availability}

Nearby weather station cloud cover data used in this analysis was provided by \textit{Visual Crossing Weather}. You can learn more about \textit{Visual Crossing Weather} and access weather data at \url{https://www.visualcrossing.com/}.The cloud cover data used for the correlation matrix was obtained from National Aeronautics and Space Administration (NASA) Langley Research Center's Prediction Of Worldwide Energy Resources (POWER) project funded through the NASA Earth Science Division. The data was obtained from the POWER Project's DAILY API version 2.10.5 on [2026/11/30]." Our own weather and turbulence data is available in a public dashboard at \url{https://dashboard.miratlas.com/d/sky-monitor/sky-monitor?from=now-7d&to=now&timezone=utc&var-sky_monitor=reeves034&refresh=5m}

\subsection*{Acknowledgments}

This project is funded by the North Dakota State Legislature and the University of North Dakota's College of Arts \& Sciences. Development of the cloud cover correlation code was assisted by Claude Code (version 2.1.332) running the Claude Opus 5.5 model (last accessed Oct 21 2026). MA reviewed the code, assessed raw data, and the results for accuracy.

\subsection*{Financial Disclosure}

None reported.

\subsection*{Conflicts of Interest}

The authors declare no conflicts of interest.

\bibliography{reference, referencesAV}

\end{document}